\documentclass[lettersize,journal]{IEEEtran}
\usepackage{amsmath,amsfonts}
\usepackage{algorithmic}
\usepackage{algorithm}
\usepackage{array}
\usepackage[caption=false,font=normalsize,labelfont=sf,textfont=sf]{subfig}
\usepackage{textcomp}
\usepackage{stfloats}
\usepackage{url}
\usepackage{verbatim}
\usepackage{graphicx}
\usepackage{cite}
\usepackage{orcidlink}

\usepackage{booktabs, multirow, makecell}
\usepackage[table]{xcolor}
\definecolor{recoonbg}{HTML}{E1F5EE}
\newcommand{\yes}{\checkmark}
\newcommand{\no}{$\times$}
\newcommand{\part}{$\sim$}

\begin{document}

\title{RECOON - Research Environment for Cyber Offensive Operations on Networks}

\author{Rui Fernandes\orcidlink{0009-0002-1365-0208}$^{1,2,3}$,
        Nuno Lopes\orcidlink{0000-0001-8897-5061}$^{1,2}$,
        Joaquim Gonçalves\orcidlink{0000-0003-2219-1816}$^{1,2}$,
        and~John Cosgrove\orcidlink{0000-0001-9003-7242}$^{3}$
        
\thanks{This work has been submitted to the IEEE for possible publication. Copyright may be transferred without notice, after which this version may no longer be accessible.}

\thanks{$^{1}$2Ai -- School of Technology, IPCA, Barcelos, Portugal (e-mail: rpfernandes@ipca.pt).}
\thanks{$^{2}$LASI -- Associate Laboratory of Intelligent Systems, Guimarães, Portugal.}
\thanks{$^{3}$TUS -- Technological University of the Shannon, Limerick, Ireland.}
}

\maketitle

\begin{abstract}
Cyber Ranges, usually known as digital twins for Cybersecurity used to learn and practice, are currently in their automation and integration era. The use of safe environments for Pentesting playgrounds is the optimal approach when referring to the Ethical Hacking learning process to avoid damage or interruption of real services.
Currently, platforms that allow the creation and management of vulnerable machines and allow Pentesting as software are commercial, or the open-source ones lack scenario-adaptability and scalability.
This paper introduces a novel Research Environment for Cyber Offensive Operations on Networks (RECOON), providing a platform for emulating vulnerable targets in an isolated network and a UI platform for Vulnerability Scans and Penetration Testing using a Pentesting Model Context Protocol (MCP).
Deployment and usable performance metrics show that RECOON uses less RAM than a usual Kali Linux running in a virtual machine. It is also able to perform Pentesting tasks, from scanning different types of targets and exploiting to achieve Remote Code Execution (RCE) with root access.
\end{abstract}


\section{Introduction}

The development of systems, platforms, and tools around Cybersecurity is an ongoing paradigm \cite{cybersecurityIntell}. The need for automation, efficiency, integration, and intelligence in these areas is still identified as a limitation in existing platforms \cite{RLandTools}.
Traditional Command Line Interface (CLI) scanners are not as attractive as they used to be. Although they are fast and straightforward, people are becoming more addicted to UI tools such as Faraday\footnote{https://docs.faradaysec.com/}. The facility of pressing a button and analysing outputs through images or tables increases the popularity of such tools.

Alongside the tools themselves, the systems and platforms related to Cybersecurity Operations (Cybersecurity Ops) are becoming powerful and easier to use. Nowadays, a single Model Context Protocol server (MCP) \cite{mcp,redteam_mcp} can bring into an existing system a set of tools that a user doesn't need to install and can execute from another machine through an API request \cite{mcp_cybersecurity}. Those MCPs with a static set of tools often lack the creativity that a human can have or the specific knowledge a specialist could bring. This makes a system more capable when used with the Human in the Loop.

A type of platform that is popular among the Cybersecurity community is the Cyber Ranges \cite{cyberranges}. It allows specialists to emulate scenarios for training and testing vulnerabilities. Often, those platforms allow the creation and setup of machines, hosts, and networks with pre-defined vulnerabilities that can be used as a war scenario for Pentesters \cite{red_vs_blue}. Those platforms can also serve as targets for other Pentesting tools, allowing for a safe and controlled environment to be benchmarked and also to train AI agents specific to the environment. Cyber Ranges are constructed according to certain standards, including realism, Isolation, Internet simulation, User and Network traffic generation, attack execution and simulation, organisational infrastructure, Collaboration, Planning, Execution, Monitoring, and Analysis \cite{cyberranges, pentora}. Such Platforms can also be targeted to specific environments, such as Industrial Control Systems (ICS) \cite{cyberranges_ics}, IT and OT networks \cite{cyberranges_itot}, Maritime Ports \cite{cyberranges_maritime_ports}, and are often designed as a gamification environment where success can be measured \cite{cyberranges_gamification}.

Often, platforms related to Cyber Ranges are oriented to learning purposes. Through gamification and Capture The Flag (CTF) competitions, these platforms can leverage vulnerable targets and gamification modules that allow users to learn while finding vulnerabilities and exploits \cite{scorpion}. Learning-oriented Cyber Ranges often use Kali Linux as an attacker and a Metasploitable image as a benchmark vulnerable machine \cite{cyexec}. Besides the whole gamification modules, some architectures include Learning analytics systems, stress detection modules, adaptive systems, points and medals \cite{scorpion}.

Platforms designed to support both Cyber Ranges and Pentesting often lack some of those or end up being limited in features or scalability to real-world scenarios.
Those who want the best of two worlds often end up setting up virtual machines or Docker for quick tests and installing tools that they will need only once. 
The complexity of setup and the lack of integration motivate the present study, where the identified problems are addressed, and the combination of blue and red sides of Cybersecurity is brought together in a platform.

This paper introduces a novel Research Environment for Cybersecurity Offensive Operations on Networks (RECOON) that provides:
\begin{itemize}
    \item a sandboxed and isolated environment for deploying and managing vulnerable target machines, ensuring network segregation from the host system;
    \item a browser-integrated Kali Linux terminal supporting multiple concurrent shell sessions with real-time command execution;
    \item a comprehensive offensive security toolset comprising over 185 tools, orchestrated through a Model Context Protocol (MCP) interface and covering network reconnaissance, web exploitation, OSINT, and password attacks;
    \item a unified web-based management dashboard providing real-time scan results, network visualisation, vulnerability reporting, and platform health monitoring in a single interface.
\end{itemize}

RECOON builds upon the foundations established by existing open-source and commercial platforms while addressing their limitations, extending the scope from traditional browser-based pentesting to emerging paradigms such as Reinforcement Learning \cite{RLandTools} and Agentic AI \ cite {LLMandRL}- driven autonomous penetration testing.

The study is organised as follows: section \ref{sec2} reviews existing works and platforms for Cyber Offensive Operations; section \ref{sec3} introduces the RECOON platform; section \ref{sec4} describes platform results and shows an end-to-end exploit using RECOON; section \ref{sec5} discusses the features, limitations, and future use cases; and section \ref{sec6} concludes the work.

\section{State of the Art} \label{sec2}

Cyber Ranges and Pentesting tools have been developed for years, being a known term in Cybersecurity. \cite{cyberranges}. 
The merger of both into Cyber Offensive Ops, although mentioned across several papers, is still in its initial phase.
The following subsections introduce existing platforms for Cyber Ranges, tools for Cybersecurity, autonomous Pentesting systems, and vulnerable targets frequently used in Cyber Ranges. 

\subsection{Evolution of Cyber Offensive Ops}
Currently, Cyber Offensive Ops are widely dispersed in different directions. The standard developments regarding Cybersecurity are around the integration of tools in a single system. Examples of those are Faraday, PentestMCP, HexStrike, and others.
Other directions include the use of Artificial Intelligence (AI). Recent developments on the use of AI for Pentest and Defence \cite{LLMandRL, cage-2} show the use of Reinforcement Learning (RL) and Large Language Models (LLMs). RL developments around the topic show reputable results on the use of RL agents for Pentesting \cite{rl_usecase}. Although the use cases show the agents' ability in Pentesting, those systems remain limited due to the defined set of attacks the agent can perform. Examples of those are NASimEmu \cite{nasimemu}, C-CyberBattleSim \cite{CCyberBattleSim}, and CyGym \cite{cygym}. More recently, LLMs are becoming popular due to their use in an agentic approach \cite{llm_usecase}. The use of LLMs to reason about a problem and decide which tool to use is a recent strategy that is not limited to the tools in the LLM's knowledge, since it also has tools available through MCP.
Examples of those are PentestGPT\cite{pentestgpt}, AutoPentest\cite{autopentest}, and SEPTA\cite{septa}.

\subsection{Existing Pentesting systems}

Known tools such as Nmap, BurpSuite, Zap, Metasploit, and others are still considered proven tools that do the job. The integration of these tools is leading to an autonomous system with an all-in-one tool that aggregates data, creates visualisations from multiple sources, and provides more detailed reports. 
An example of this is Faraday, an open-source collaborative vulnerability management platform that runs different security tools in the background and centralises their findings. It provides multiple visualisation and reporting options, supports real-time vulnerability discovery, and can schedule scan pipelines. Since version 5.20.1 (2026), Faraday also exposes an official MCP server, allowing LLMs and other agentic AI clients to query and manage its vulnerability data. More recently, the developers released Faraday AI under a subscription plan.

An AI extension tool is CyberStrikeAI\footnote{https://github.com/Ed1s0nZ/CyberStrikeAI}, which covers most of the idea of Faraday but adds a layer of AI on top, providing an AI assistant with a Retrieval Augmented Generation (RAG) database and the connection with existing MCPs. 

Metasploit \cite{scriptkiddies_metasploit} is an exploitation framework, offering wide coverage of pentesting modules. Its open-source edition, the Metasploit Framework, remains actively maintained, while Rapid7 also offers Metasploit Pro, a commercial edition that adds a GUI, automation and reporting

The MITRE CALDERA\footnote{https://github.com/apache/caldera}, defined by MITRE as an Automated Adversary Emulation Platform, is an open source platform that covers a wide range of Pentesting phases, covering the MITRE ATT\&CK Framework\footnote{https://attack.mitre.org/}. It consists of Agents (the targets of the operation), Abilities (individual tactics/techniques that execute specific commands), Adversaries (collections of abilities organised into procedures), and Operations (where adversaries execute against agents, either automatically or manually). Although the wide coverage of tools usually does not focus on AI or MCPs, it is possible to use plugins with AI that serve as Command and Control (C2) agents.

A Cyber Range designed to be exploited rather than focused on exploitation is the KYPO Cyber Range\footnote{https://github.com/cyberrangecz}, an open-source platform for managing cybersecurity training environments. Where users can create new scenarios and develiver it for different users through deployment in the cloud. It allows for Dynamic sandbox provisioning, Adaptive training paths, Real-time feedback, and Centralized user management. While hosting vulnerable targets, it does not support any Pentesting directly. It allows users to step inside a machine to execute commands, but it has no tool execution through AI or attack chains.

UNIWA RANGE \cite{uniwa_range}, developed by the University of West Attica is a container-based Cyber Range that combines Docker technology, DevOps automation, and cloud infrastructure designed to support students in learning offensive security and supporting CTF competitions at the university. It allows the creation of three scenarios of vulnerable machines that can be used for vulnerability assessment and Pentesting. Although the authors describe the development of the platform, it isn't open source.

From this review of a state-of-the-art Pentesting system, it is notable that the capabilities of the systems are very different from each other, not having one that covers it all. The development of RECOON, further detailed in this paper, seeks to support all its features, increasing the possibility of expansion in multiple directions. From supporting Cyber Ranges environments and Pentesting, it can be used in multiple scenarios. Table \ref{tab:comparison1} shows the comparison of the identified systems.


\begin{table*}[t]
\centering
\caption{Comparison of RECOON against related tools and academic platforms.}
\label{tab:comparison1}
\renewcommand{\arraystretch}{1.25}
\setlength{\tabcolsep}{5pt}
\begin{tabular}{l|cc|ccc|cc}
\toprule

\multirow{2}{*}{\textbf{Platform}} &
\multicolumn{2}{c|}{\textbf{Cyber Range Env.}} &
\multicolumn{3}{c|}{\textbf{Pentesting Kit}} &
\multicolumn{2}{c}{\textbf{App Capabilities}} \\

\cmidrule(lr){2-3}\cmidrule(lr){4-6}\cmidrule(l){7-8}

 &
\makecell[c]{\small Vuln.\ machine \\ \small hosting} &
\makecell[c]{\small Isolated \\ \small environment} &
\makecell[c]{\small Kali Linux \\ \small terminal} &
\makecell[c]{\small Multi-tool \\ \small support} &
\makecell[c]{\small MCP \\ \small orchestration} &
\makecell[c]{\small Mgmt.\ \\ \small dashboard} &
\makecell[c]{\small Results \\ \small persistence} \\

\midrule

Faraday              & \no  & \part & \no  & \yes & \no & \yes & \yes \\
CyberStrikeAI        & \no  & \part & \part & \yes & \no & \yes & \yes \\
Metasploit Pro       & \no  & \no  & \no  & \yes & \no & \yes & \yes \\
MITRE Caldera        & \no  & \part & \no  & \part & \no & \yes & \yes \\


KYPO Cyber Range     & \yes & \yes & \part & \part & \no & \part & \yes \\
UNIWA Range          & \yes & \yes & \no  & \part & \no & \part & \yes \\

\midrule

\rowcolor{recoonbg}
\textbf{RECOON}      & \yes & \yes & \yes & \yes & \yes & \yes & \yes \\

\bottomrule
\end{tabular}

\smallskip
\footnotesize
\yes~=~fully supported;\quad
\part~=~partial or limited support;\quad
\no~=~not supported.
\end{table*}

\subsection{Cybersecurity Emulation Platforms}

Existing browser-based Cybersecurity Emulation Platforms are popular among new Cybersecurity learners. Examples of these are TryHackMe\footnote{https://tryhackme.com/} and HacktheBox\footnote{https://www.hackthebox.com/}. Both are known for their guided learning paths and Capture the Flag (CTF) challenges. Those web platforms are updated constantly by the same users who use the platform to learn. New challenges can be submitted to be available for everyone, and ongoing competitions run weekly and at special times. Both are commercial, so they're not available to everyone and aren't intended to be integrated with other plugins. Another platform that serves both subscription and free users is PentesterLab\footnote{https://pentesterlab.com/}, which offers the same type of web app, guided learning paths, and structured difficulty as the ones identified. Although having a free version, its popularity isn't as much as the others.

Free-to-use platforms are VulnHub\footnote{https://www.vulnhub.com/} and PicoCTF\footnote{https://picoctf.org/}. VulnHub offers local vulnerable machines based on virtual machines images. The image of the machines can be downloaded and then uploaded to a virtual machine hoster. PicoCTF is also online and free, providing CTF challenges.

While the popularity of those platforms has been increasing over the past few years, and recent updates (certifications, AI security learning paths, and others) are gaining more attention, there are limitations that they do not address.

RECOON, the platform introduced in this paper, is an innovative platform that focuses not on the learning path but on the integration and expansion of the platform to meet the community's needs. It fits in the same type of browser-based access, allowing it to be self-hostable or in cloud deployment and open source. It gives the user the ability to deploy new vulnerable machines and more than one scenario up and running, the use of MCP tools for Cybersecurity, and use a custom toolchain. These features place RECOON as a reference platform to learn Pentesting, conduct real-world Pentesting, and establish a platform that can be further integrated with AI agents.

The comparison of RECOON against online Cybersecurity training and practice platforms can be seen in Table \ref{tab:comparison2}.


\begin{table*}
\centering
\caption{Comparison of RECOON against online cybersecurity training and practice platforms.}
\label{tab:comparison2}
\renewcommand{\arraystretch}{1.25}
\setlength{\tabcolsep}{5pt}
\begin{tabular}{l|ccc|cc|c|cc}
\toprule

\multirow{2}{*}{\textbf{Platform}} &
\multicolumn{3}{c|}{\textbf{Training Orientation}} &
\multicolumn{2}{c|}{\textbf{Access \& Deployment}} &
\multicolumn{1}{c|}{\textbf{Target Mgmt.}} &
\multicolumn{2}{c}{\textbf{Toolchain}} \\

\cmidrule(lr){2-4}\cmidrule(lr){5-6}\cmidrule(lr){7-7}\cmidrule(l){8-9}

 &
\makecell[c]{\small Browser-based \\ \small access} &
\makecell[c]{\small Guided \\ \small learning paths} &
\makecell[c]{\small Structured \\ \small difficulty} &
\makecell[c]{\small Open source \\ \small / free} &
\makecell[c]{\small Self- \\ \small hostable} &
\makecell[c]{\small User-deployable \\ \small targets} &
\makecell[c]{\small MCP \\ \small orchestration} &
\makecell[c]{\small Custom \\ \small toolchain} \\

\midrule

HackTheBox           & \yes & \yes & \yes & \no  & \no  & \no  & \no  & \no  \\
TryHackMe            & \yes & \yes & \yes & \no  & \no  & \no  & \no  & \no  \\
PentesterLab         & \yes & \yes & \yes & \part & \no  & \no  & \no  & \no  \\
VulnHub              & \no  & \no  & \part & \yes & \yes & \part & \no  & \part \\
PicoCTF              & \yes & \part & \yes & \yes & \no  & \no  & \no  & \no  \\

\midrule

\rowcolor{recoonbg}
\textbf{RECOON}      & \yes & \no  & \no  & \yes & \yes & \yes & \yes & \yes \\

\bottomrule
\end{tabular}

\smallskip
\footnotesize
\yes~=~fully supported;\quad
\part~=~partial or limited support;\quad
\no~=~not supported.
\end{table*}
\section{RECOON} \label{sec3}

This section introduces the Research Environment for Cyber Offensive Operations on Networks (RECOON) as a platform focused on the offensive Cybersecurity field. The following subsections focus on the platform architectures, implementation details, deployment, features and functionalities, available tools, and the use of those.

\subsection{Platform Architecture}

The platform development consists of Docker containers to allow modularity, isolation, and future development and re-use of services. The goal of a single web application was inspired by the easy-to-use interface with an all-in-one page, making use of slide tabs to ensure organisation and a friendly user experience.
The first implementation design is the split between the frontend and backend sides. On the frontend side, there is the web service developed in Next.js, deployed with Node.js, which is responsible for presenting the UI. On the backend side, a platform service developed with Python deals with the system logic, offering a REST API to the frontend. It is also responsible for the connection to Kali Linux. It is the service that is used to host the tools of the RECOON platform. It offers a Kali terminal in the UI and a set of Pentesting tools. The use of tools is provided by an MCP server, Nyxstrike. 
On the backend side, the Postgres database, which stores platform users and scan results. All those Docker containers operate in a shared network.
On a different network, run the targets, which are the vulnerable machines. Each machine is deployed on a separate container sharing the same network, by default, which can be augmented to allow lateral movement operations.

\begin{figure*}[t]
  \centering
  \includegraphics[scale=0.6]{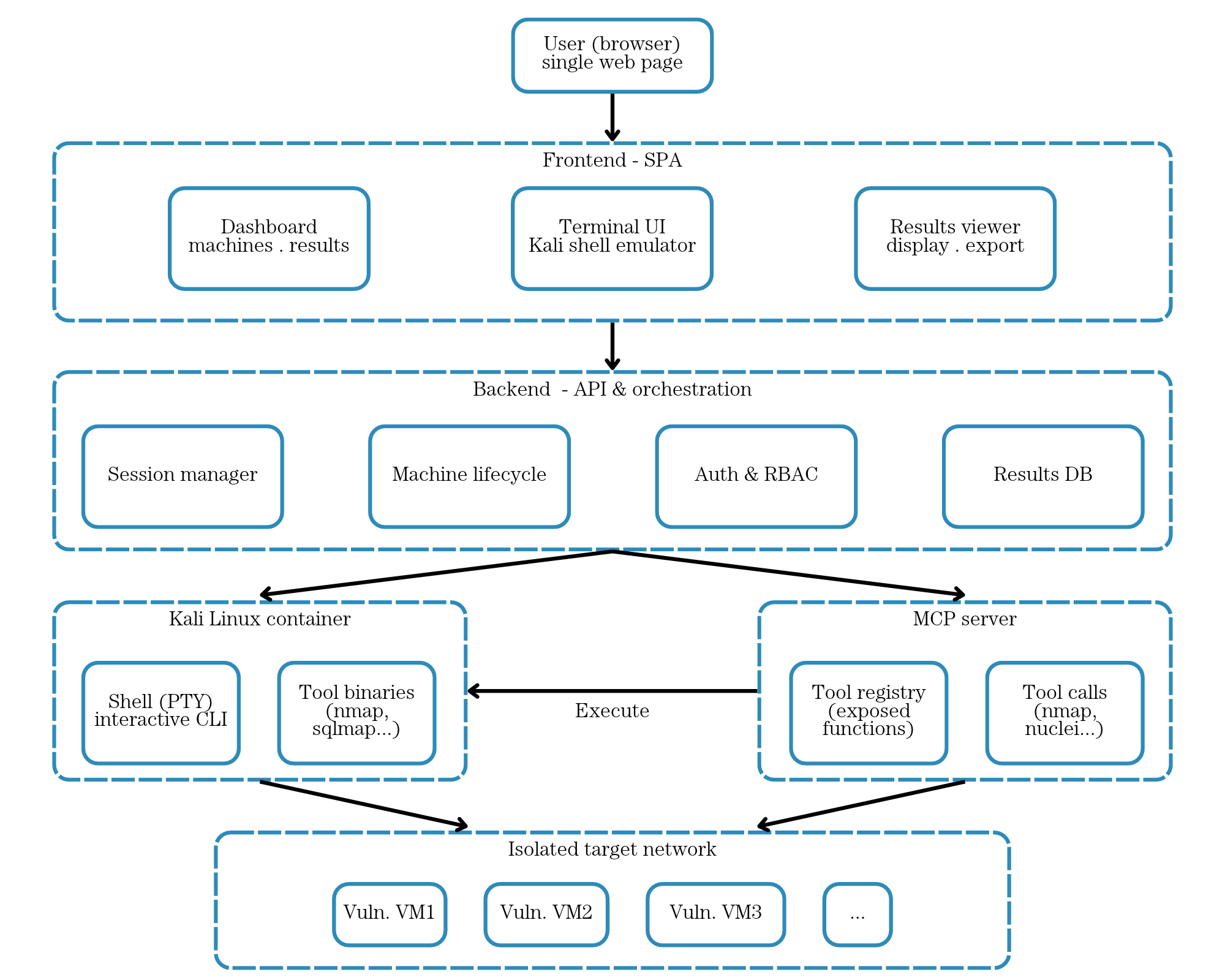}
  \caption{RECOON platform architecture}
  \label{platform_architecture}
\end{figure*}

Figure \ref{platform_architecture} illustrates the RECOON architecture.

\subsection{Features and Functionalities}

After the login page, the user has access to a dashboard. On the left, the user can manage the available machines, the use of Pentesting tools, and a health verification of all the containers. In the middle, a UI terminal replicating a Kali Linux shell is presented. The user can open or close more than one shell, rename them and write commands that are executed directly on the Kali container. On the right tab, which is minimised by default, there is the Scan Results tab. It shows the results in a table format with IP, MAC vendor, timestamp, and number of ports open per host. For each host, the open ports and services, CVEs, and endpoints have been enumerated. It also displays a network map showing the scanned machines in each network, along with their IPs. The hosts are marked with an outside circle in a colour code representing green hosts where there aren't CVEs or red nodes where there are CVEs with a high CVSS. The user can delete or refresh the scan results and also download an HTML report with all the information.

The functionalities that RECOON offers serve the interests of different users. It allows simple users that needs a easy Linux terminal without needing to install a virtual machine or WSL. It also allows other advanced users who need a solid platform to work on Pentesting or host a Cyber Range.

\subsection{Scanning and Exploitation Tools}

The scanning and exploitation tools are offered by an MCP server that runs on the Kali Linux container. The MCP used is the open-source NyxStrike \footnote{https://github.com/CommonHuman-Lab/nyxstrike}, previously known as the Hexstrike \footnote{https://github.com/0x4m4/hexstrike-ai} MCP, which offers a description for each tool and the available arguments in a web interface. It ensures the correct use of the tool, providing a friendly description as context. Although the tools can be accessed by Kali itself, the parameters and descriptions would be properly passed by default, avoiding syntax errors. The use of an MCP is motivated by the recent popularity of LLMs and Agentic AI, which can lead to further developments on the RECOON platform.
It also allows the change of Linux distribution if the user desires to keep the MCP layer on top, or, in a different scenario, the change from using a local MCP to an MCP on a different machine.

NyxStrike offers around 185 tools with huge support from the Cybersecurity community, with new features being developed weekly. Besides the tool exposure to the other containers, it also provides a dashboard of the health of the MCP, showing all supported tools, installed and not installed, logs of usage, and other metrics.
Supported tools cover Network reconnaissance, Web exploitation,
Wireless security, OSINT, intelligence gathering, Password attacks, Cloud and API security, among others.

Regarding the use of tools in the interface, it can be used in three ways. The easiest is the command-line execution on the UI interface, which triggers the MCP tool "command-line". The other available option is to click a button. For scanning, the default tool configured is Nmap. Then the other tools, the installed ones, are listed in a drop-down button, and when selected, the parameters can be set. Each tool runs in the background, allowing for multiple tools to be called simultaneously. At the end of an execution, the Scan Results tab will be updated, and a pop-up will show up alerting to the completion of the tool process.

\subsection{Integrated Kali Linux on browser}

The Kali Linux UI is a real-time shell that offers the user the ability to interact with a Kali terminal embedded on a browser. The user can manage the shell tabs according to their needs and use.

The commands executed will produce a change of behaviour in the rest of the application. The logs from the Docker container are parsed through a set of regexes that look for scan outputs. For example, the result of an nmap, depending on the parameters used, will be parsed to populate the scan results tab. Hosts, services, CVEs, and endpoints found will be displayed in the results table. The host scanned will also be displayed in the network graph.

Although the system is meant to be used for offensive operations, most of the users might be beginners regarding the use of exploitation tools. To prevent malicious tools from being used against the user's machine, some safety guidelines were implemented. The use of tools through the command line and by the UI when targeting localhost or the 127.0.0.1 IP will be blocked, warning the user of the danger of it. Those security precautions can be disarmed in the settings tab.

\subsection{Plug-and-Play vulnerable machines sandbox}

A set of vulnerable machines was loaded onto the platform to allow users an easy and straightforward setup of known vulnerable machines. Focusing on network vulnerabilities, the images Metasploitable2\footnote{https://docs.rapid7.com/metasploit/metasploitable-2/} and Metasploitable3\footnote{https://github.com/rapid7/metasploitable3} are available. Focused on web vulnerabilities, it has the OWASP Juice Shop\footnote{https://owasp.org/www-project-juice-shop/}, the OWASP Web Goat\footnote{https://owasp.org/www-project-webgoat/}, and the DVWA\footnote{https://github.com/digininja/DVWA} machines.

All those machines are separate Docker containers that can be started or shut down through the interface. To deal with overlapping ports, the platform uses exposed ports by ensuring different tunnelling ports to localhost on the browser. With that, all ports become accessible through localhost.

It is also possible for the user to upload a Dockerfile that will be treated as a new vulnerable machine that has the same privileges and isolation as the others.

\subsection{Deployment}

\begin{figure*}
  \centering
  \includegraphics[width=\textwidth]{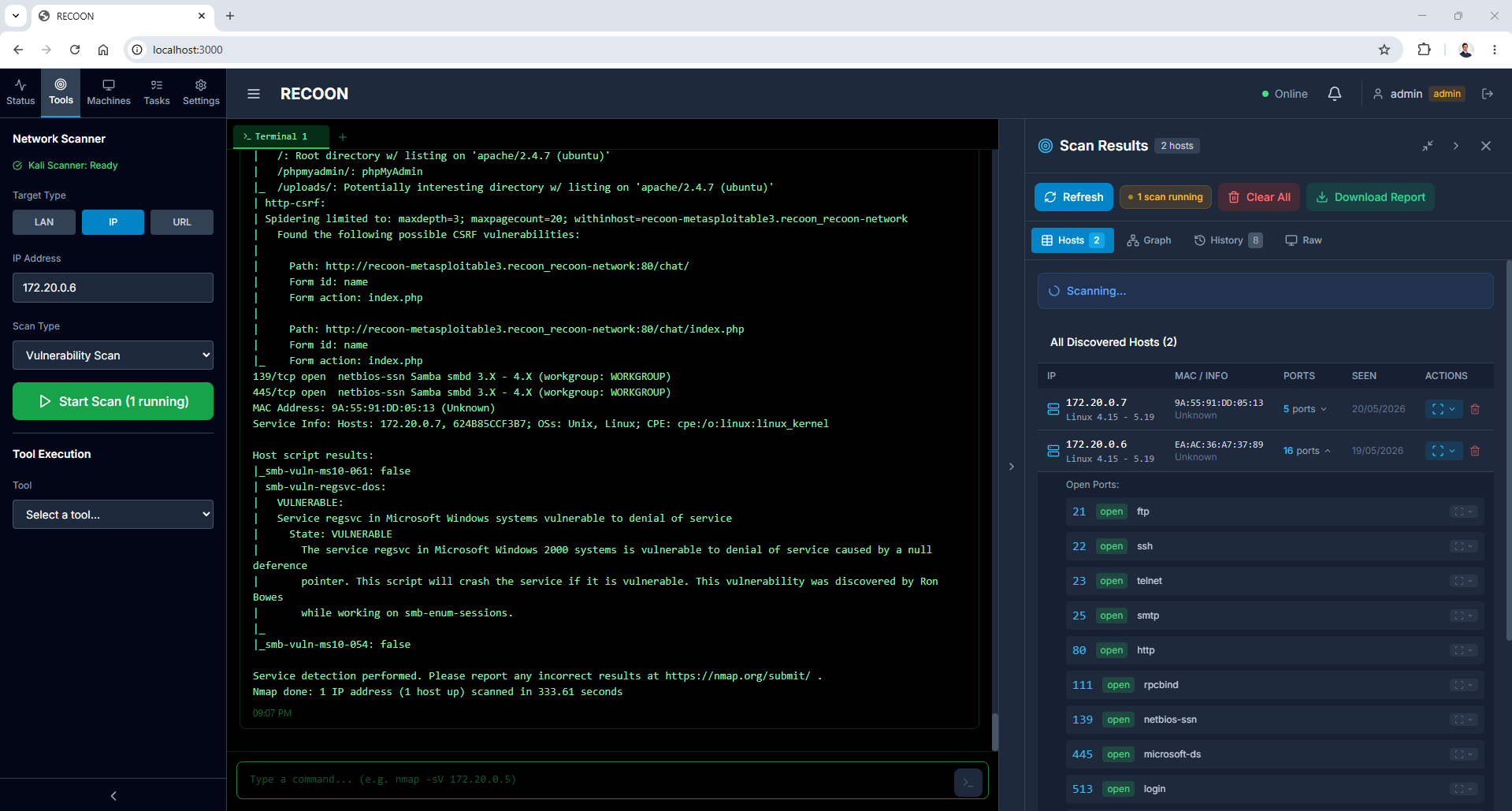}
  \caption{RECOON platform screenshot}
  \label{platform_screenshot}
\end{figure*}

The setup of the RECOON platform leads to a single dependency, the Docker Desktop application. Once installed, the user can clone the RECOON repository from GitHub and just deploy the containers. Access to the platform can be done through the private IP on localhost port 3000 to access the web interface. A screenshot of the platform, after being deployed, is shown in Figure \ref{platform_screenshot}, showing an nmap result in the centre and the scan results in a table format on the right.
The repository can be accessed from the GitHub repository: https://github.com/ruipcf/RECOON.

\section{Results} \label{sec4}

To validate the RECOON platform and compare it against baseline approaches, this section introduces a deployment benchmark in subsection \ref{sec4.1} and an exploit use case in subsection \ref{sec4.2}.

\subsection{Deployment Benchmarks} \label{sec4.1}
Cyber Ranges and Research Environments for Cybersecurity often rely on CTF metrics (time to exploit and scalability performance). On the other side, Penetration Testing systems rely on the variety and quantity of tool support. Joining both in one platform - RECOON - the validation of the platform to cover all of those, including the deployment itself, compared to standard existing methods.
A conventional way to replicate RECOON would be to set up a virtual machine, download the Kali Linux distribution and a vulnerable machine image, and set up those. Doing that, the user would have access to an attacker and a vulnerable machine. Kali already brings Pentesting tools, other, more specific, could then be downloaded. RECOON becomes simpler in a way that by installing the Docker Desktop app, cloning the GitHub repository, and running a "docker compose" command, the overall system would be up and running in around 10 to 15 minutes, which includes a frontend/backend app, supported by a database on a Kali machine, and a set of vulnerable targets.

Regarding scalability, the Docker-based app would allow an easy deployment to a cloud if needed, but it can also run on mostly low-cost computers, with the need for 30 GB of disk space. Regarding real-time resource needs, it has a total of 546 MB of RAM needed, while the Self-Hosted VM would need 2205 MB.
This deployment benchmark can be seen in Table \ref{tab:recoon_vs_selfhosted}.

\begin{table}[b]
\centering
\caption{RECOON vs Self-Hosted (Kali + Metasploitable2)}
\label{tab:recoon_vs_selfhosted}

\renewcommand{\arraystretch}{1.25}
\setlength{\tabcolsep}{4pt}

\begin{tabular}{l|cc}
\toprule

\multirow{2}{*}{Setup \& Performance Metrics} &
\multicolumn{2}{c}{Deployment} \\

\cmidrule(l){2-3}

 &
\makecell[c]{\small RECOON} &
\makecell[c]{\small Self-Hosted} \\

\midrule

Setup dependencies
    & \makecell[c]{Docker Desktop\\Git clone repository \\ Docker compose up}
    & \makecell[c]{VMware \\ Kali VM \\ Target VM} \\

\midrule

RAM - Kali                   & 163.2 MB  & 1,990.7 MB \\
RAM - Metasploitable2        & 199.1 MB  & 166.7 MB   \\
RAM - Backend + Frontend     & 120.3 MB  & N/A        \\
RAM - Database               & 64.04 MB  & N/A        \\
RAM - Hypervisor overhead    & 0 (shared kernel) & 48.2 MB \\

RAM - Total                  & 546.6 MB  & 2,205.6 MB \\

\midrule

Fast scan (-T4 -F -O)              & 1.67 s   & 2.04 s   \\
Deep scan (--script vuln,vulners)  & 563.82 s & 323.91 s \\

\bottomrule
\end{tabular}
\end{table}

\subsection{Exploit Case Study} \label{sec4.2}
\begin{figure}[b]
  \centering
  \includegraphics[width=\columnwidth]{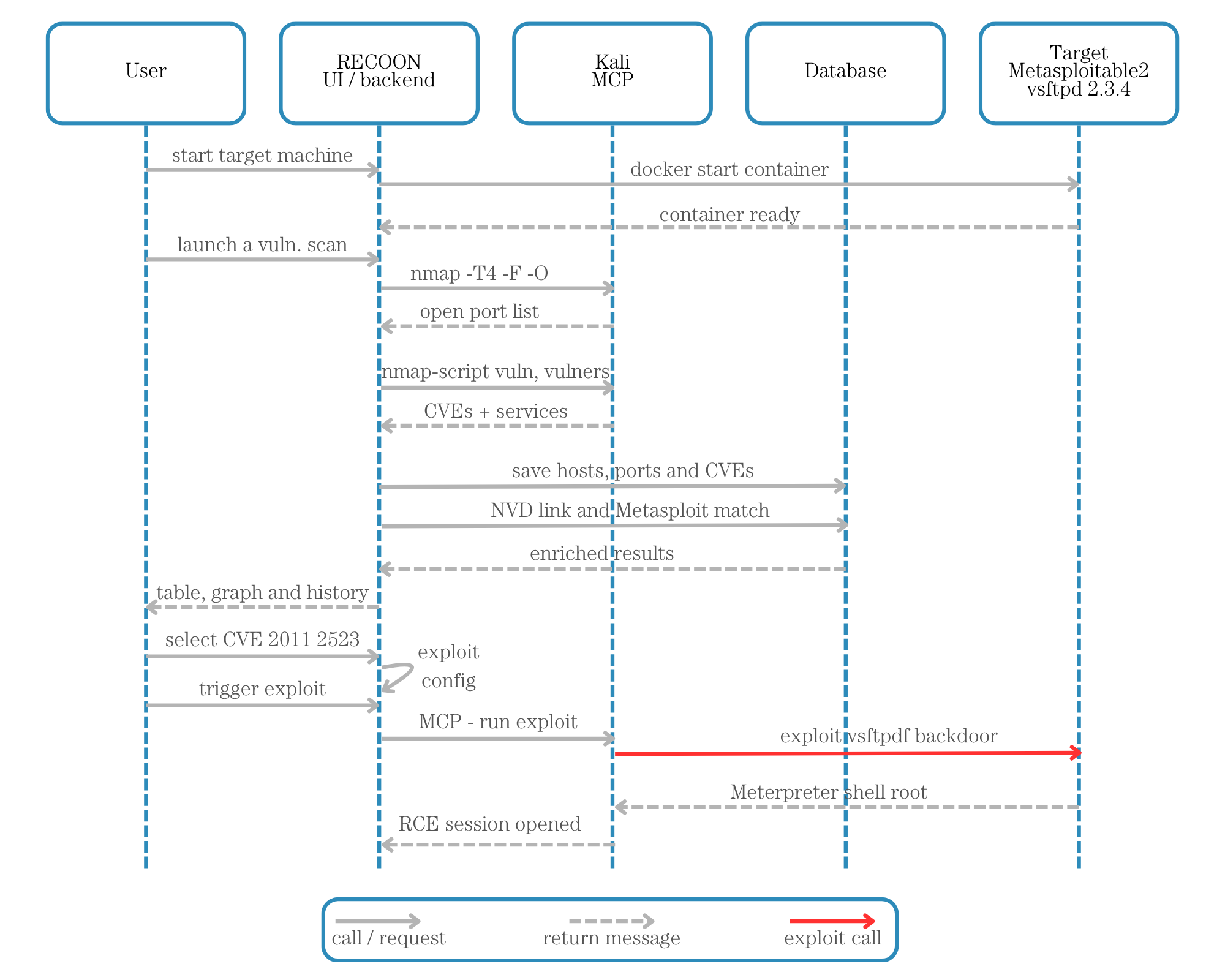}
  \caption{RECOON UML sequence diagram illustrating the exploit use case.}
  \label{fig:platform_UML}
\end{figure}

An end-to-end exploit was conducted to assess RECOON's capacity to scan and compromise a target host. The user starts by launching Metasploitable 2 from the RECOON dashboard, which triggers a Docker start command to the target container via the backend. Once the machine is running, the user initiates a vulnerability scan either through the Kali terminal or the tool panel on the left sidebar by providing the target IP.
The vulnerability scan executes two sequential nmap commands. The first runs with flags '\texttt{-T4 -F -O}' to rapidly identify open ports and the operating system. The second, restricted to the discovered open ports, runs with '\texttt{-sV --script vuln,vulners}' to enumerate service versions and match them against known CVEs, reducing scan time by narrowing the scope. The results are then enriched with NVD references for each CVE found, and the Metasploit database is queried for compatible exploit modules. All results are persisted to the database and reflected in the RECOON dashboard, including the scan table, network graph, and history views.
The user then selects a CVE to exploit directly from the results table. In this case, CVE-2011-2523 was selected, a vulnerability affecting vsftpd 2.3.4 on port 21 with a CVSS score of 10.0, the highest possible severity, allowing unauthenticated Remote Code Execution. Upon selection, RECOON automatically populates the exploit parameters, setting the \texttt{RHOST} and \texttt{RPORT} to the target values. The exploit is then triggered through the MCP interface, which invokes the corresponding Metasploit module against the target. The exploited service returns a shell with root access, which is persisted within the Kali container and accessible to the user via the terminal UI. The full interaction chain is illustrated in Figure~\ref{fig:platform_UML}.

\section{Discussion} \label{sec5}

It was presented in Section \ref{sec2} regarding Related Work, a comparison between existing Cyber Ranges and Pentesting systems and RECOON, showing that RECOON was able to bring novelty across multiple domains. 
On Cyber Range Environments, RECOON can actively host four vulnerable machines: WebGoat, DVWA, Juice Shop, Metasploitable2, Metasploitable3, and with the capacity of having more loaded by the user. All of that in an isolated environment different from the RECOON platform. Related to Pentesting support, it brings the Kali Linux terminal capable of running tmux shells in the background and allowing RCE in other exploited machines. It also supports different tools on screen, the use of MCP (Nyxstrike), and real-time execution. Regarding other useful capabilities on such an app, it highlighted the management dashboard with a table and visualisation of results persisted across sessions and scans.

Compared to online Cybersecurity platforms for training, RECOON stands out as being open source, self-hostable, with the ability for users to deploy different targets, the MCP orchestration, and the custom toolchain.

A wide range of scans and exploits were tested on the available vulnerable targets, showing that RECOON can, by a click of a button, gain Remote Code Execution (RCE) access as root. This shows the ability of the platform, based on a UI, to find vulnerabilities and exploit them. When comparing RECOON with a standard Kali running in a VM in terms of command execution, such as an nmap, it was noticed in Table \ref{tab:recoon_vs_selfhosted} that for a fast nmap scan, RECOON needed 1.67s while the standard took 2.04s. For a Deep scan, including a search for vulnerabilities, RECOON took 563 s while the standard Kali took only 323, which is almost half the time. This is due to the fact that while the standard Kali just prints the results in a table format, RECOON at that time prints the results, saves them into a database, presents them in a table and graph format, and also searches for Metasploit exploit modules for each CVE found. This already points the user to the next phase of exploiting a target.

While the authors recognise the RECOON platform is a solid way to deploy vulnerable targets and has the ability to perform Pentesting and Vulnerability Assessment on a wide range of assets, we acknowledge that further developments can improve the current platform. Currently, the app focuses on Metasploit as the exploit engine, which is although it supports a wide variety of exploits, it is limited. Another improvement is regarding the output parser, where the results from tools can be filtered to fill the results scan table and graph.

Given the hype and the recent promising results of Reinforcement Learning, an Agentic AI through LLMs, the RECOON could benefit from having an Agent to perform autonomous Pentesting, increasing efficiency and vulnerability findings. 
\section{Conclusion}  \label{sec6}

Current Cybersecurity research environments present a wide range of capabilities but still lack the integration of both emulation targets and pentesting tools.

This work presents a novel Research Environment for Cyber Offensive Operations on Networks (RECOON), which serves as a Cybersecurity platform capable of hosting a Cyber Range comprising a set of vulnerable machines isolated from the main platform. It also supports a set of Pentesting tools through an MCP hosted on Kali Linux. All in a Docker container, allowing easy deployment and scalability to the cloud. RECOON shows that with simplicity to set up, less RAM needed, and a small overhead of time to execute commands, a usual Kali running in a virtual machine can perform Pentesting tasks. An end-to-end exploit is described to show the ability of RECOON to compromise a given target.

RECOON stands for the state-of-the-art similar platforms covering a wide range of features for Cybersecurity and is created to be further developed through the already in use MCP, which can allow for easy integration with Agentic AI or Reinforcement Learning agents.
\section*{Acknowledgment}
This paper was funded by national funds and FCT/MCTES (PIDDAC), through the Foundation for Science and Technology, I. P. (FCT) under the scope of the project \url{UID/05549/2025} ( \url{https://doi.org/10.54499/UID/05549/2025}), \url{LASI-LA/P/0104/2020} (\url{https://doi.org/10.54499/LA/P/0050/2020}) 
and FCT, through the individual research grant \url{PRT/BD/154919/2023} with the corresponding DOI \url{https://doi.org/10.54499/PRT/BD/154919/2023}.
This paper was also partially funded by the project “CyberPRAISE - Cybersecurity research for PRivAte, Intelligent and truStablE solutions”, (\url{NORTE2030-FEDER-01820300}), supported by the European Regional Development Fund (ERDF), through the Northern Regional Operational Program | NORTE2030, under the PORTUGAL 2030 Partnership Agreement.

\bibliographystyle{IEEEtran}
\bibliography{src/bibliography}

\vfill

\end{document}